\documentclass[trackchanges,twocolumn]{aastex701}

\usepackage{amsmath}

\revised{\today}

\usepackage{graphicx}
\usepackage{txfonts}
\usepackage{color}
\usepackage{hyperref}
\usepackage{natbib}

\graphicspath{{./}{figure/}}

\begin{document}

\title{Effect of Light-Travel Delay on the Emission from the Twisted Relativistic Jets}

\author[orcid=0009-0006-9884-6128]{Xu-Fan Hu}
\affiliation{Tsung-Dao Lee Institute, Shanghai Jiao-Tong University, Shanghai, 1 Lisuo Road, 201210, People's Republic of China}
\email{ebr105@sjtu.edu.cn}

\author[orcid=0000-0002-8131-6730]{Yosuke Mizuno}
\affiliation{Tsung-Dao Lee Institute, Shanghai Jiao-Tong University, Shanghai, 1 Lisuo Road, 201210, People's Republic of China}
\affiliation{School of Physics \& Astronomy, Shanghai Jiao-Tong University, Shanghai, 800 Dongchuan Road, 200240, People's Republic of China}
\affiliation{Key Laboratory for Particle Physics, Astrophysics and Cosmology (MOE), Shanghai Key Laboratory for Particle Physics and Cosmology, Shanghai Jiao-Tong University, 800 Dongchuan Road, Shanghai, 200240, China}
\email[show]{mizuno@sjtu.edu.cn}

\author{Christian M. Fromm}
\affiliation{Institut f\"ur Theoretische Physik und Astrophysik, Universit\"at W\"urzburg, Emil-Hilb-Weg 31, 97074 W\"urzburg, Germany}
\affiliation{Institut f\"ur Theoretische Physik, Goethe Universit\"{a}t Frankfurt, Max-von-Laue-Str. 1, 60438 Frankfurt, Germany}
\email{christian.fromm@uni-wuerzburg.de}

\begin{abstract}
Relativistic radiative transfer calculations often adopt the so-called fast-light approximation, in which the fluid is frozen during photon propagation. 
This approximation can alter the predicted variability when the light-crossing and fluid-evolution timescales are comparable. 
We implement a restricted slow-light prescription in the special relativistic polarized radiative transfer module \texttt{RaptorP}, assembling slices of the variable region from fluid snapshots at the appropriate emission times. 
Applying this method to a magnetized relativistic jet with a developing current-driven kink instability, we compare observational signatures from fast-light and slow-light approximations across different viewing angles and observing frequencies. 
We found that the emission from the slow-light approximation enhances the variability amplitude of flux, linear polarization degree, and polarization angle at small viewing angles, with fractional variability of flux approximately twice the fast-light value at $10^3$--$10^4$~GHz. 
We interpret the enhanced variability in terms of equal-arrival-time sampling of moving emitting structures and its coupling to Doppler modulation. 
Light-travel-time effects therefore need not smooth out jet variability, which is seen in horizon-scale emission. 
The underlying mechanism is not specific to current-driven kink instabilities and would be relevant for other relativistic jets with rapidly evolving flow structures.
\end{abstract}


\section{Introduction}

Time-dependent emission and polarization provide probes of the dynamics and magnetic structure of relativistic jets.
In blazars, whose approaching jets are viewed at small angles to the line of sight, relativistic beaming makes the observed emission particularly sensitive to the direction of the radiating plasma \citep[e.g.,][]{urry1995,raiteri2017}.
Changes in flux, linear polarization degree, and electric-vector position angle (EVPA) can therefore reflect both intrinsic plasma evolution and changes in flow geometry \citep[e.g.,][]{marscher2010,raiteri2017}.
For example, optical-to-radio monitoring of CTA~102 led \citet{raiteri2017} to interpret its long-term flux and spectral variability, including an extreme optical outburst of approximately six magnitudes, in terms of orientation changes in a curved, inhomogeneous jet.
Polarization and imaging provide complementary evidence: during the 2009 activity of PKS~1510$-$089, a $720^\circ$ optical EVPA rotation accompanied a sequence of flares, culminating in a bright optical and $\gamma$-ray event as a moving knot crossed the 43~GHz VLBI core \citep{marscher2010}.
These observations motivate calculations that connect evolving jet geometry to both the amplitude and timing of the received radiation.

Interpreting these observables requires a mapping from the evolving jet to the radiation received by a distant observer: 
Photons arriving simultaneously can have been emitted at different positions and different times.
A common simplification \citep[e.g.][]{younsi2012,moscibrodzka2018,bronzwaer2018} in relativistic radiative transfer calculations is the fast-light approximation, which constructs each synthetic image from a single fluid snapshot.
This treatment includes the local relativistic transformations of the radiative coefficients, but neglects fluid evolution during photon propagation. 
Slow-light approximation instead samples the fluid at the emission times appropriate to a common photon arrival time. 
It includes finite light-travel delay to reach the observer.
The distinction becomes important when the light-travel time through the emitting region is comparable to the timescale of its evolution. 

Previous calculations demonstrate that the importance of the slow-light effect in relativistic radiation transfer depends on the source model and the observable under consideration. 
\citet{bronzwaer2018} found relatively small differences in light curves between fast-light and slow-light approximations for the two-dimensional magnetized accretion flow onto a black hole studied with \texttt{RAPTOR}.
Similar trends are also found in \citet{zhou2026}.
For a strictly stationary emitting flow, time-dependent sampling introduces no variability by itself; in an evolving flow, however, it can alter both temporal and spatial observables.
In the jet-launching region of M\,87, \citet{tsunetoe2026} showed that slow-light transfer stretches and smooths helical or loop-like image features, changing the apparent jet morphology. 

For a large-scale propagating jet, the light-travel delay has an impact on flux and morphology.
\cite{aloy2003} injected a compact blob of matter into a precessing jet, and found that most observable features were not simply related to fluid bulk motions but instead a complex combination of bulk and phase motions, viewing angle selection effects, and nonlinear interactions between perturbations and the underlying jet and/or ambient medium.
\cite{saiz-perez2025} investigated the double-sided jet cases and raised an interesting phenomenon that time delay effects and relativistic beaming caused an asymmetry, with one jet evolving near conically and the other one parabolically on certain observation epochs.
It is further pointed out by \cite{whitehead2026} that the brightness ratio of the double-sided jets could be correctly retrieved only if the light-travel delay is taken into consideration.

On the other hand, jets with modulations of the geometry or dynamics may demonstrate transient features, such as a twist in relativistic jets.
Current-driven kink instabilities provide a physically motivated setting in which to investigate this phenomenon. 
Their nonlinear evolution produces twisted structures in magnetized relativistic jets \citep{mizuno2014,hu2025a}, while radiative calculations associate kink evolution with quasi-periodic flux and polarization signatures \citep{dong2020}. 
Using the special relativistic extension \texttt{RaptorP} of the polarized general relativistic radiation transfer code \texttt{RAPTOR} \citep{bronzwaer2018,bronzwaer2020}, \citet{hu2025b} investigated the polarized emission of an over-pressured jet containing recollimation shocks and a kink-active region. 
Those calculations adopted the fast-light approximation.
A controlled comparison using the same fluid evolution is therefore needed to establish how finite light-travel delay modifies these transient signatures.

In this work, we implement a slice-based slow-light prescription within the variable region of the jet and compare it with fast-light calculations across different viewing angles and frequencies. 
We examine the total flux, linear polarization degree, and polarization angle, distinguishing absolute variability amplitudes from fractional variability.

The paper is organized as follows.
Section~\ref{me} describes the radiative transfer method and simulation setup. Section~\ref{re} presents the comparison and explains the role of equal-arrival-time sampling. 
Section~\ref{con} discusses the implications for interpreting jet variability and the applicability of the mechanism beyond kink-driven distortions.

\section{Methods}\label{me}

\texttt{RaptorP} \citep{hu2025b} solves polarized radiative transfer in Minkowski spacetime using \texttt{PLUTO} data on uniform or nonuniform Cartesian grids. 
The polarized transfer equation has the form
\begin{equation}\ \frac{\mathrm{d}}{\mathrm{d}\lambda}
	\begin{pmatrix}
		I \\
		Q \\
		\mathcal{U} \\
		\mathcal{V}
	\end{pmatrix}=
	\begin{pmatrix}
		j_I \\
		j_Q \\
		j_U \\
		j_V
	\end{pmatrix}-
	\begin{pmatrix}
		\alpha_I & \alpha_Q & \alpha_U & \alpha_V \\
		\alpha_Q & \alpha_I & \rho_V & -\rho_U \\
		\alpha_U & -\rho_V & \alpha_I & \rho_Q \\
		\alpha_V & \rho_U & -\rho_Q & \alpha_I
	\end{pmatrix}
	\begin{pmatrix}
		I \\
		Q \\
		\mathcal{U} \\
		\mathcal{V}
	\end{pmatrix}\label{eq:rt_eq}
\end{equation}
where $j$, $\alpha$, and $\rho$ denote the emission, absorption, and Faraday rotation or conversion coefficients, respectively. The radiative coefficients are evaluated in the local fluid rest frame and transformed consistently for integration along the ray.

\begin{figure}
 \centering
 \includegraphics[width=0.5\columnwidth]{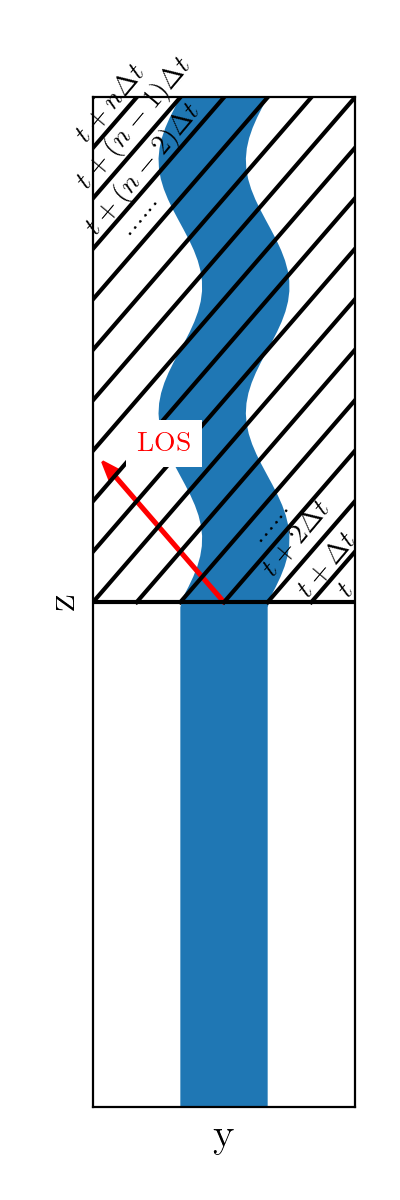}
 \caption{Schematic picture of the restricted slow-light prescription. Light-travel-time delays are included only in the upper, kink-active region; the remaining volume is treated in the fast-light approximation.}
 \label{fig:slow}
\end{figure}

For a distant observer in the direction $\mathbf{n}$, equal-arrival-time sampling in flat spacetime satisfies
\begin{equation}
 t_{\rm obs}=t_{\rm em}+\frac{\mathbf{n}\cdot\mathbf{r}}{c},\label{eq:arrival}
\end{equation}
where $\mathbf{r}$ and $t_{\rm em}$ are the position and time of emission, and a constant propagation time from the source to the observer has been subtracted. Cosmological redshift is not included in this definition. 
This relation defines the relative emission times sampled along the line of sight. 
We implement the following prescription for restricted slow-light treatment:
\begin{enumerate}
 \item We identify the spatial region where significant time-dependent variations in the physical quantities occur. Time-dependent sampling is restricted to this region. The remaining volume, where the physical quantities evolve comparatively slowly, is treated using the fast-light approximation. This strategy reduces the input/output (I/O) cost while retaining the time-dependent evolution in dynamically active regions. (Figure~\ref{fig:slow}).
 \item We divide the selected region into slices along the line of sight and assign each slice an emission time relative to a reference slice. Although the code adopts a pinhole camera setting, the parallel-ray approximation is adequate when the camera distance largely exceeds the source size ($10^6 L_{\rm unit}$ in our case).
 \item During initialization, we populate the slices with fluid data from the corresponding simulation snapshots. We combine consecutive data in the $y$ and $x$ directions into a single read to reduce the I/O load. The transfer calculation then operates on this assembled volume, avoiding simultaneous storage of the full snapshot sequence during ray integration.
\end{enumerate}

\begin{figure}
	\centering
	\includegraphics[width=0.495\columnwidth]{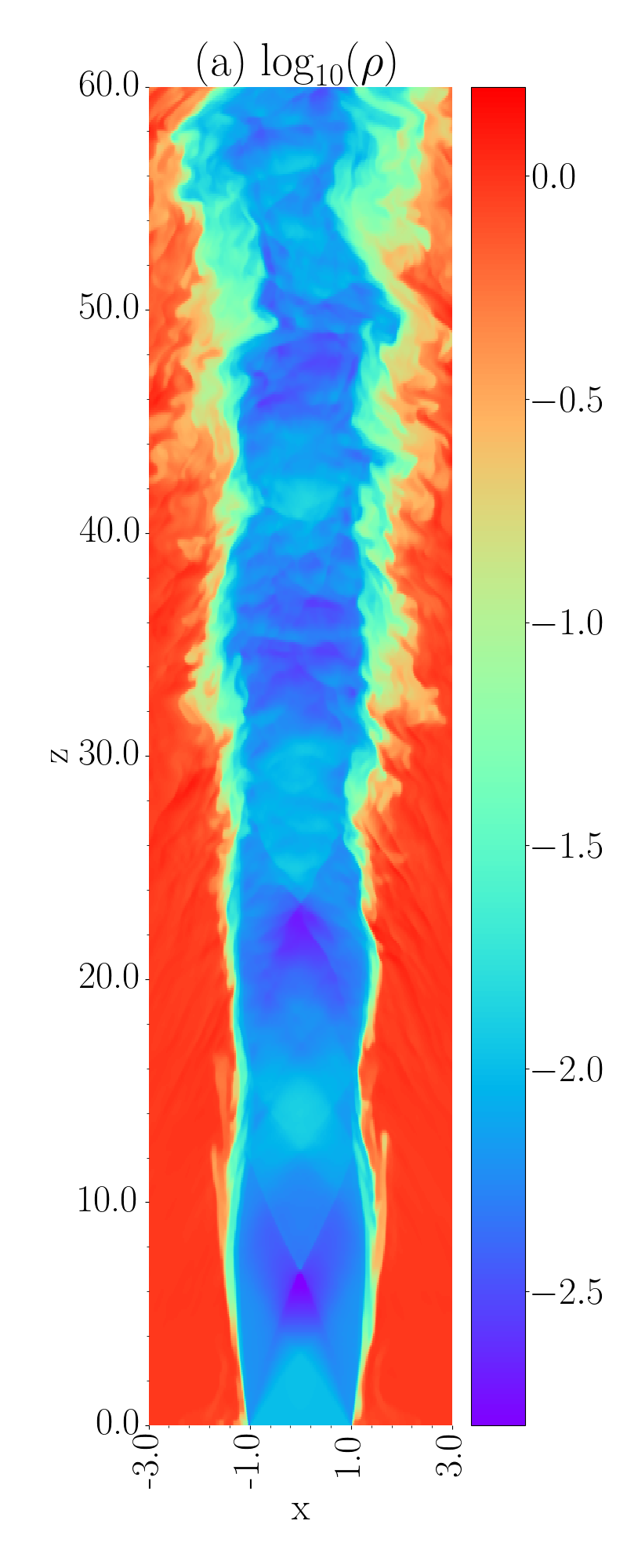}
	\includegraphics[width=0.495\columnwidth]{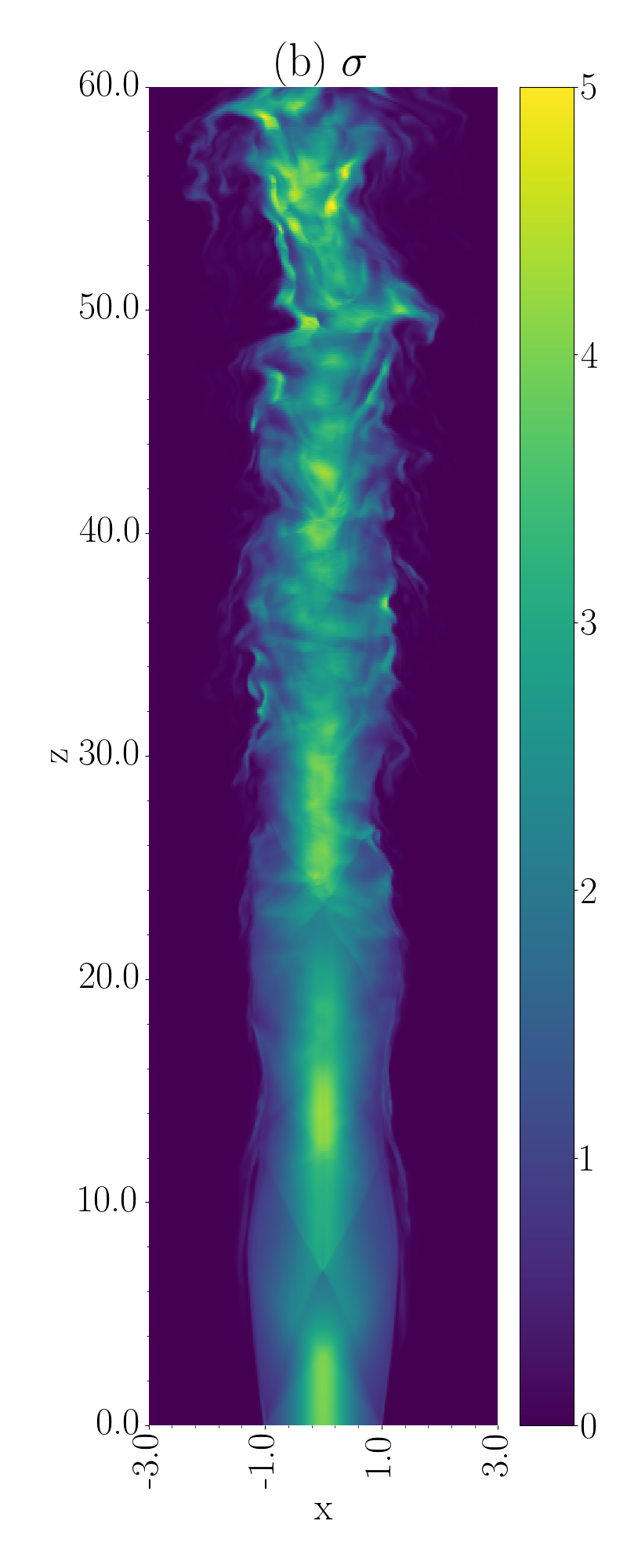}
	\caption{2D axial distribution of (a) logarithmic density, (b) magnetization of over-pressured magnetized jet at $t=400$ code units.}
	\label{fig:rmhd}
\end{figure}

\begin{figure*}
 \centering
 \includegraphics[width=0.99\textwidth]{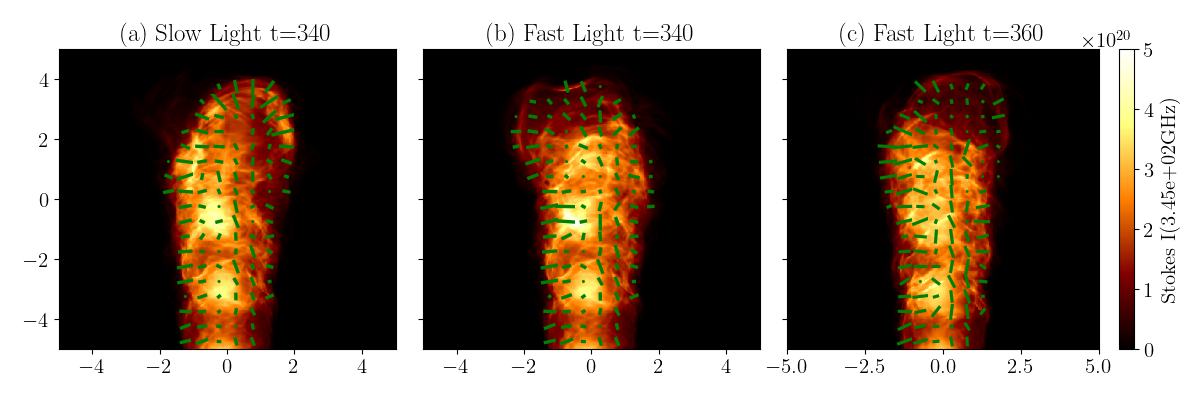}
 \caption{Comparison of 345~GHz slow-light and fast-light images at a viewing angle of $10^\circ$. Panel (a) shows the slow-light image for the reference time $t=340$; panels (b) and (c) show fast-light images at $t=340$ and 360 in code units. The upper part of the slow-light image samples a later emission time and resembles the corresponding region in panel (c). Green segments indicate EVPAs, with segment length proportional to the linear polarization degree.}
 \label{fig:com}
\end{figure*}

We apply the two transfer prescriptions (slow and fast-light approximation) to the same simulation used by \citet{hu2025b}: 
3D relativistic magnetohydrodynamic simulations of the over-pressured magnetized jet that excited a current-driven kink instability, corresponding to model \texttt{MHD3} of \citet{hu2025a}. 
The jet has an injected bulk Lorentz factor $\Gamma=3$ and a magnetization $\sigma=b^2/\rho\simeq1$--$3$ in the region of interest, where $b$ is the magnetic-field magnitude in the fluid rest frame and $\rho$ is the rest-mass density in code units. The domain extends to $60R_j$ along the jet axis. 
Figure~\ref{fig:rmhd} shows the 2D axial distribution of density and magnetization at $t=400$ code units.
Relatively stable recollimation shocks occupy $z\in[0,40]R_j$, while the jet is twisted in $z\in[40,60]R_j$ caused by the development of current-driven kink instability. 
We therefore restrict time-dependent sampling to the latter region.
The center of the camera field is set to $z = 50$. 
The field of view is $10 \times 20$ with a resolution of 400 $\times$ 400 pixels.

For the radiative calculations, we adopt $M_{\rm BH}=6.5\times10^7\,M_\odot$, a mass unit $M_{\rm unit}=10^{26}$~g, and a length unit $L_{\rm unit}=R_j=100GM_{\rm BH}/c^2=100r_g$. 
The distance is set to 16.8~Mpc.
These choices give magnetic-field strengths of approximately $1$--$10$~G in the jet and a jet power of $3.1\times10^{42}$~erg~s$^{-1}$. 
The time unit is $t_{\rm unit}=R_j/c=100t_g\simeq8.9$~hr. We adopt the thermal Maxwell--J\"uttner electron distribution considered by \citet{hu2025b},

\begin{equation}
f(\gamma_e,\Theta_e)=\frac{\gamma_e^2\beta_e}{\Theta_e K_2(1/\Theta_e)}
\exp\!\left(-\frac{\gamma_e}{\Theta_e}\right),
\end{equation}
where $\gamma_e$ and $\beta_e=v_e/c$ are the electron Lorentz factor and dimensionless speed, $\Theta_e=kT/(m_ec^2)$ is dimensionless electron temperature, and $K_2$ is the modified Bessel function of the second kind. 

The slow-light implementation of \texttt{RaptorP} is available in the project repository.\footnote{\url{https://github.com/Lace-t/RaptorP}}

\section{Results}\label{re}

\subsection{Image comparison}

First, we try to compare the images between the fast-light and slow-light.
For this image comparison, we use an observing frequency of 345~GHz, where the emission is optically thin, and a viewing angle of $10^\circ$ to the jet axis. 
The relative light-travel time across this region is approximately 20 $t_{unit}$, or approximately 7.4 days with the adopted scaling.

The analyzed time series starts from $t=300$ code units, spans about 400 $t_{unit}$, and covers tens of kink cycles in the quasi-steady phase. 
We adopt a cadence of 2 to read retard data and output the ray-traced result, which guarantees the output cadence is much smaller than the kink rotation timescale.

Figure~\ref{fig:com} compares the slow-light image at the reference time $t=340$ with the fast-light images at $t=340$ and 360. 
Both images show the bright knots by recollimation shocks and kinked jet structure, which corresponds to the development of current-driven kink instability.
The fast-light images show the change in the jet's transverse orientation over the time interval between $t=340$ and 360. 
With the reference time defined at the lower part of the selected region, the upper part of the slow-light image samples a later fluid state, as expected for equal-arrival-time sampling. 
Compared to the panel (c), the slow-light image exhibits a brighter contour, which is caused by the Doppler modulation (see Sec.~\ref{sec:doppler} for more detail).
Thus, in the slow-light treatment case, the upper part of the image shows a similar structure to that seen in the fast-light image at $t=360$, but the lower part of the image is well matched with the fast-light image at $t=340$.  

\begin{figure}
 \centering
 \includegraphics[width=0.99\columnwidth]{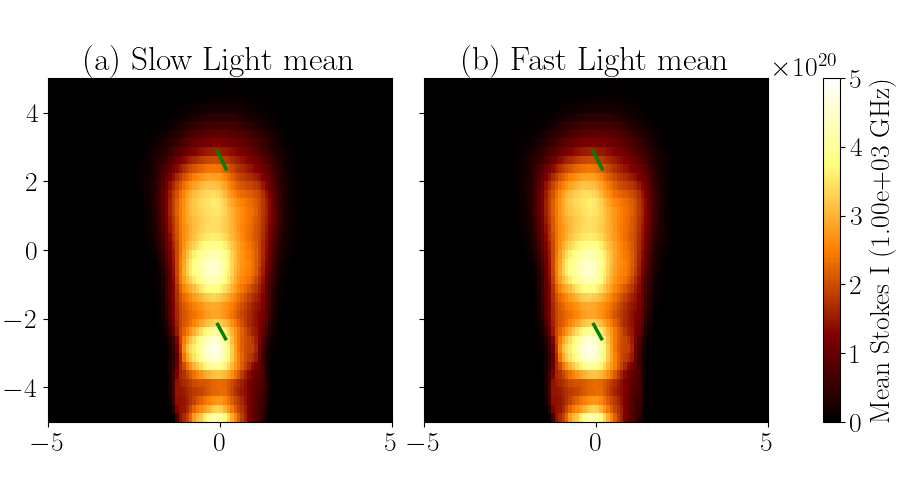}
 \caption{Time-averaged (t=300-690) ray-traced images for the slow-light (left) and fast-light (right) at $10^3$~GHz.}
 \label{fig:time}
\end{figure}

The light-travel effect alters the time when observers receive the signal, but the total radiation energy is conserved.
We confirm this by comparing time-averaged ray-trace images in the $t=300$-$690$ time range at $10^3$~GHz in Figure~\ref{fig:time}. Images in both slow-light and fast-light cases are matched well.
A similar effect is seen in \cite{tsunetoe2026}.

\subsection{Doppler modulation at different inclination angles}\label{sec:doppler}

\begin{figure*}
 \centering
 \includegraphics[width=0.99\textwidth]{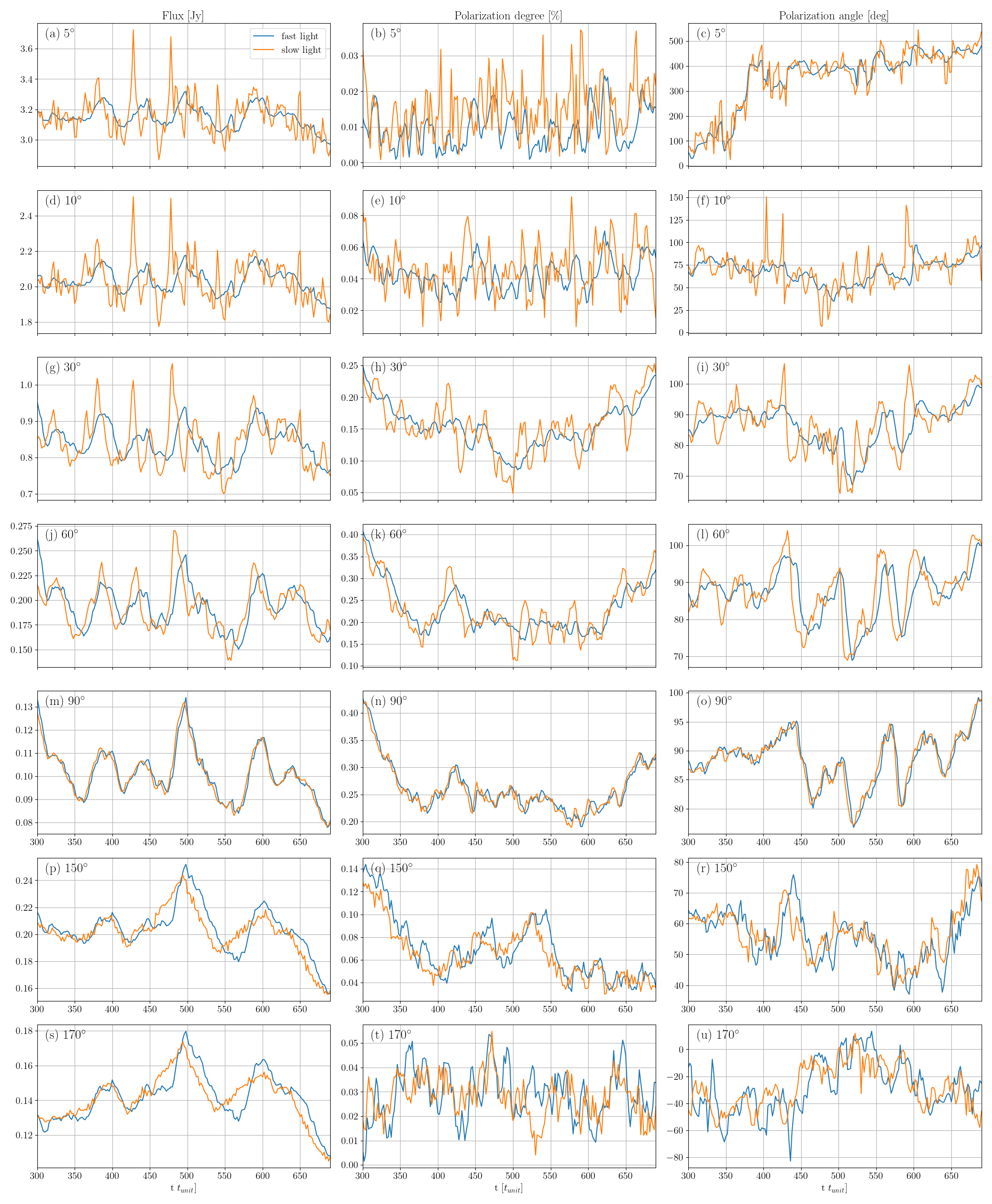}
 \caption{Time series of total flux (left), linear polarization degree (middle), and polarization angle (right) at $10^3$~GHz, calculated with the fast-light (blue) and slow-light (orange) prescriptions. The viewing angles are $5^\circ$, $10^\circ$, $30^\circ$, $60^\circ$, $90^\circ$ and $150^\circ$, and $170^\circ$, from top to bottom. Here we adopted the first snapshot used in the slow-light treatment to calculate the fast-light. So there is a time delay between the fast-light and the slow-light, which also depends on the inclination angle. Polarization angles are unwrapped to remove artificial $180^\circ$ discontinuities. Time is in code units.}
 \label{fig:tds}
\end{figure*}

Figure~\ref{fig:tds} compares the light curves of flux, polarization degree, and polarization angle at $10^3$ GHz from fast-light and slow-light approximations to different inclination angles $i=5^\circ$, $10^\circ$, $30^\circ$, $60^\circ$, and $90^\circ$. 
At small viewing angles, the slow-light approximation preserves the long-time variability pattern but produces sharper enhancement and larger flux variations. 
The peak time is also shifted earlier than that in the fast-light approximation.
The difference generally becomes smaller toward an edge-on view; at $i=90^\circ$, the two calculations agree closely. 
For viewing angles above $90^\circ$, the slow-light case appears to exhibit a little less variability while a time lag in the comparison with the fast-light case becomes more significant.
This time-lag originates from the fact that we used the first snapshot of the slow-light to calculate the corresponding fast-light result.
Therefore, the slow-light would be slightly ahead in phase.
The multi-angle light curves clearly suggest that, light-travel times do not act simply as a smoothing kernel for this evolving relativistic jet.

To interpret this behavior, it is useful to distinguish the local transformation of the emissivity from the sampling of a moving emitting region. 
Current-driven Kink instability develops a transverse displacement in relativistic jets.
Along the jet axis, the displacement follows a helical pattern.
Take one plasma blob from the jet, and its Doppler factor is
\begin{equation}
\delta=\frac{1}{\Gamma(1-\beta\cos\theta)},\label{eq:doppler}
\end{equation}
where $\theta$ is the angle between its local velocity and the line of sight; 
it does not need to be equal to the viewing angle $i$ to the mean jet axis. The invariance of $j_\nu/\nu^2$ gives
\begin{equation}
j_\nu=\delta^2j'_{\nu'},\qquad \nu'=\nu/\delta,\label{eq:emissivity}
\end{equation}
where primes denote the fluid rest frame. 
Both fast and slow-light approximations include this local transformation. 
Their difference is that a frozen snapshot and an equal-arrival-time surface intersect a moving emitting structure differently.

We consider an optically thin blob moving at constant velocity, with negligible intrinsic evolution during the relevant photon crossing time. 
Along a photon path, $d\mathbf r=\mathbf n\,ds$ and $dt=ds/c$. The Lorentz transformation to the blob frame then gives the following,
\begin{equation}
dt'=\Gamma\left(dt-\frac{\mathbf v\cdot d\mathbf r}{c^2}\right)
=\frac{ds}{c\delta},\qquad ds'=c\,dt'=\frac{ds}{\delta}.
\end{equation}
Consequently, integration through the moving blob yields
\begin{equation}
I_{\nu,\mathrm{SL}}=\int\delta^2j'_{\nu'}\,ds
=\delta^3\int j'_{\nu'}\,ds'
=\delta^3 I'_{\nu'}.\label{eq:blobboost}
\end{equation}
Here the comoving intensity is evaluated along the aberrated ray direction. 
The additional factor of $\delta$, relative to the local emissivity transformation, arises from integration through the moving source. 
This is the familiar specific-intensity transformation for a moving source \citep{urry1995}. 
The frequency shift in $I'_{\nu'}$ must also be retained when predicting emission at a fixed observing frequency.

Comparison with a frozen snapshot requires a consistent specification of the source geometry. 
For example, in a uniform blob viewed along its velocity, a comoving thickness $\ell'$ corresponds to a snapshot thickness $\ell'/\Gamma$. 
In this case,
\begin{equation}
I_{\nu,\mathrm{FL}}=\frac{\delta^2}{\Gamma}j'_{\nu'}\ell',
\qquad
\frac{I_{\nu,\mathrm{SL}}}{I_{\nu,\mathrm{FL}}}
=\Gamma\delta=\frac{1}{1-\beta\cos\theta},
\end{equation}

\begin{figure*}
 \centering
 \includegraphics[width=0.99\textwidth]{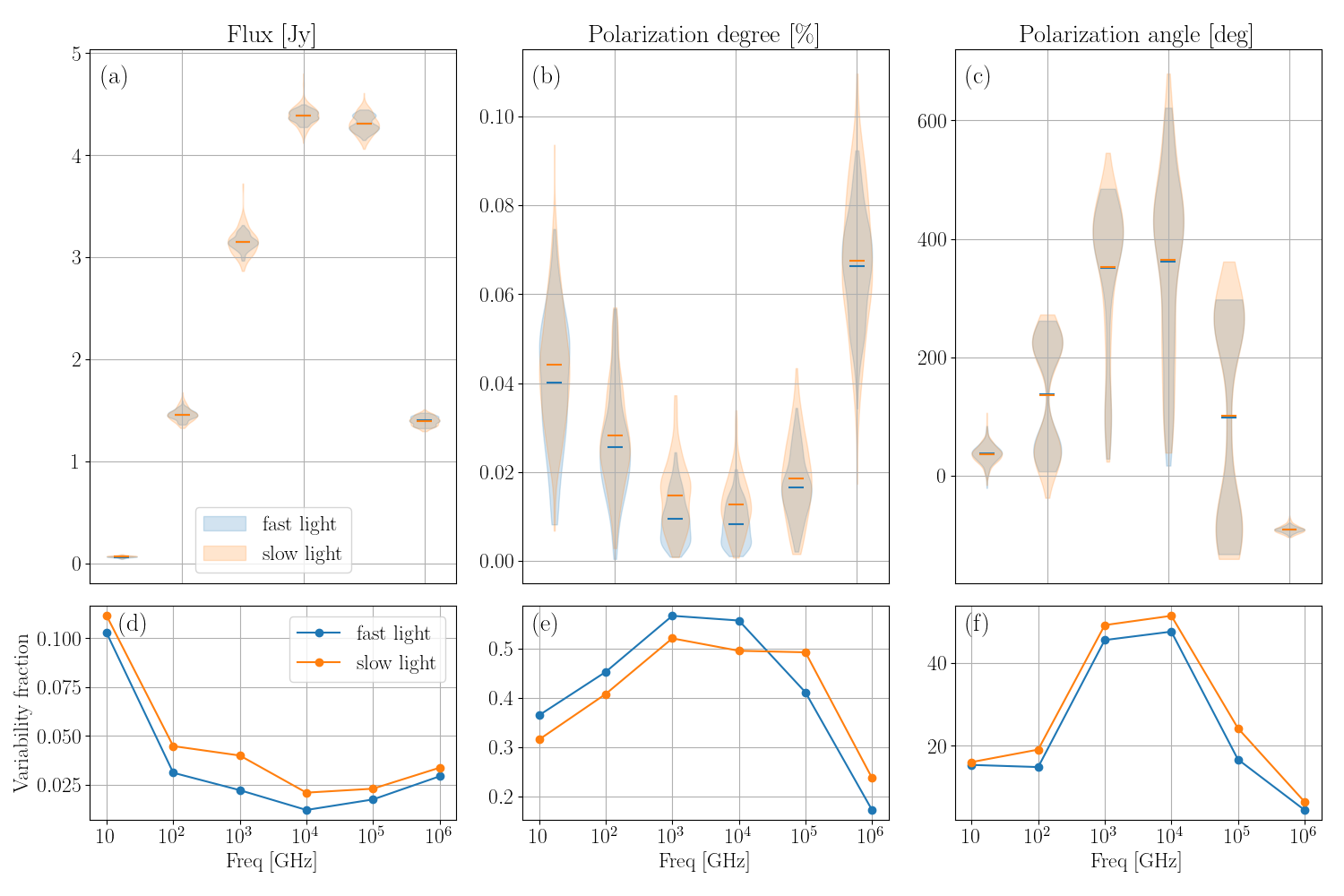}
 \caption{Frequency dependence of the total flux, linear polarization degree, and polarization angle for fast-light (blue) and slow-light (orange) approximations at an inclination angle of $5^\circ$. Top: violin plots showing the distributions of the time-series values. The horizontal lines mark the mean value. The polarization angle distributions use unwrapped angles. Bottom: variability fraction measures for the corresponding quantities. For the polarization angle statistic in panel (f), angles are remapped to a $180^\circ$ interval.}
 \label{fig:vio}
\end{figure*}

At small inclination angles, approaching motion therefore compresses the arrival intervals of radiation from a moving element. 
In a twisted jet driven by current-driven kink instability, changes in the local velocity direction couple this time mapping to Doppler modulation. 
Therefore, equal-arrival-time sampling can produce more concentrated flux enhancements than frozen-snapshot integration. 
This mechanism also causes similar larger variability in linear polarization degree and polarization angle, as is shown in the middle and right columns of Figure~\ref{fig:tds}.
At large inclination angles, this factor becomes approximately 1, which explains the coincidences seen in lower panels of Figure~\ref{fig:tds}.

\subsection{Frequency dependence}\label{sec:frequency}

Figure~\ref{fig:vio} compares the temporal distributions and variability measures across observing frequencies. 
The time-averaged flux spectra in panel (a) are approximately the same for the two prescriptions, while their distribution widths differ. 

To separate variability from the mean spectral shape, panel (d) shows the fractional flux variability. 
At low frequencies, where synchrotron absorption is important, the two prescriptions give relatively similar values. 
Their difference increases toward $10^3$--$10^4$~GHz, where the fractional variability of the slow-light approximation is approximately twice higher than that of the fast-light approximation. 
At the highest frequencies, the emission region from the kinked structure in the jet is tiny, and the relative enhancement becomes smaller. 

The polarization degree behaves differently from the total flux. 
The slow-light approximation generally increases both its mean value and its absolute variability amplitude, as illustrated by the distributions in panel (b). 
In the fast-light prescription, the light crosses the "static" fluid. 
Therefore, it passes through different components of the jet.
However, the relativistic jet moves nearly at the speed of light.
This means that the light is moving within the same jet component if we observe in the lab-rest frame.
That enhances the linear polarization emission.
However, its fractional variability is lower over several of the sampled frequencies (panel~(e)), in particular at lower frequencies. 
These trends are compatible: normalizing an absolute variation by a mean that increases more strongly reduces the fractional variation. 

The slow-light approximation also results in a more variable polarization angle (panel~(c)), similar to the flux.
To measure the variability of polarization angles correctly, we remap them to a 180-degree cycle, as is shown in panel~(f).
However, the fast-light approximation itself already varies violently. Thus, this difference is not significant.

It is worthwhile to notice that the integrated light path crosses both the time-dependent kinked region and relatively stationary recollimation shock region at an inclination angle of $5^\circ$.
If we exclude the stationary region, the variability will be much higher.

\section{Discussion and Conclusions}\label{con}

We have implemented a slice-based, restricted slow-light approximation in \texttt{RaptorP} to account for finite light-travel delay within the variable region of a relativistic jet. 
By assembling the emitting volume from fluid snapshots at the required emission times, the method avoids holding the full snapshot sequence in memory during ray integration. 
Applying it to the same kink-unstable jet used in the previous study of \citet{hu2025b}, which used a fast-light approximation, isolates the effect of time-dependent sampling on the synthetic emission.

The principal result is that finite light-travel delay does not need to smooth out jet variability as seen in the time variability of horizon-scale emission. 
Slow-light approximation enhances the total-flux variations at small viewing angles, while the difference decreases toward an edge-on view. 
At $10^3$--$10^4$~GHz, the fractional flux variability is approximately twice larger than that of the fast-light approximation. 
The mean polarization degree and its variability amplitude also increase, although its fractional variability can decrease because of the higher mean value. 
The polarization angle also exhibits additional variations, but its fractional variability increases slightly because the original variability is already violent. 

The moving-blob calculation in Section~\ref{sec:doppler} clarifies why a simple temporal-smoothing picture is insufficient in our study.
The local $\delta^2$ emissivity transformation is already included in the fast-light approximation, while the integration in the slow-light approximation through the moving source supplies the additional factor of $\delta$ in the transformation to $\delta^3 I'_{\nu'}$.
The slow-light prescription takes the emission time compression of an approaching plasma into account properly, which is different from the fast-light approximation by a factor of $1/(1-\beta\cos\theta)$.
$\cos\theta$ term successfully explains the inclination-angle dependence in the comparisons (Figure~\ref{fig:tds}).
Meanwhile, the $\beta$ term indicates a larger difference for a highly relativistic blob. 

In this work, we attempt to model the twist in relativistic jets driven by current-driven kink instability, which provides the time variability. 
There are several possible mechanisms for the origin of time variability in relativistic jets.
Time-dependent changes in the jet injection direction, such as jet precession \citep[e.g.,][]{aloy2003,liska2018}, and deflection through interactions with dense clouds in the surrounding medium \citep[e.g.,][]{choi2007} can produce emitting flows whose velocity directions vary in space and time.
Such flows may exhibit similar effects when their relativistic motion and spatial coherence concentrate radiation on equal-arrival-time surfaces. 
The amplitude and sign of the resulting change are not universal: 
they depend on the viewing geometry, pattern and fluid velocities, opacity, and correlations between emitting regions. 
The present simulation demonstrates the mechanism in a dynamically self-consistent setting, while its general formulation motivates applications to a broader class of nonsteady relativistic jets.

Notice that the current jet model does not include the jet propagation. 
Therefore, it cannot reproduce the observation asymmetry proposed by \citet{saiz-perez2025}.
In the future study of the large-scale jets such as M\,87, we will apply the slow-light treatment and test how it changes the ray-traced images.

\begin{acknowledgments}
This work was supported by the National Key Research and Development Program of China (grant No. 2023YFE0101200), the National Natural Science Foundation of China (grant Nos. 12273022, 12511540053, W2641030), and the Shanghai Municipality Orientation Program of Basic Research for International Scientists (grant No. 22JC1410600). 
C.M.F. acknowledges support from the DFG research grant ``Jet physics on horizon scales and beyond" (Grant No.  443220636) within the DFG research unit ``Relativistic Jets in Active Galaxies" (FOR 5195).
X.F.H. acknowledges support from the T.~D. Lee Scholarship.
The simulations were performed on the Astro cluster at the Tsung-Dao Lee Institute and the Siyuan-1 cluster at the Center for High Performance Computing, Shanghai Jiao Tong University.
\end{acknowledgments}

\bibliography{main}

@ARTICLE{dong2020,
       author = {{Dong}, Lingyi and {Zhang}, Haocheng and {Giannios}, Dimitrios},
        title = "{Kink instabilities in relativistic jets can drive quasi-periodic radiation signatures}",
      journal = {\mnras},
         year = 2020,
        month = may,
       volume = {494},
       number = {2},
        pages = {1817-1825},
          doi = {10.1093/mnras/staa773},
archivePrefix = {arXiv},
       eprint = {2003.07765},
 primaryClass = {astro-ph.HE},
       adsurl = {https://ui.adsabs.harvard.edu/abs/2020MNRAS.494.1817D}
}

@ARTICLE{hu2025a,
       author = {{Hu}, Xu-Fan and {Mizuno}, Yosuke and {Fromm}, Christian M.},
        title = "{Numerical investigation of instabilities in over-pressured magnetized relativistic jets}",
      journal = {\aap},
         year = 2025,
        month = jan,
       volume = {693},
          eid = {A154},
        pages = {A154},
          doi = {10.1051/0004-6361/202451573},
archivePrefix = {arXiv},
       eprint = {2411.17389},
 primaryClass = {astro-ph.HE},
       adsurl = {https://ui.adsabs.harvard.edu/abs/2025A&A...693A.154H}
}

@ARTICLE{hu2025b,
       author = {{Hu}, Xu-Fan and {Jiang}, Hong-Xuan and {Mizuno}, Yosuke and {Fromm}, Christian M. and {Vaidya}, Bhargav},
        title = "{Quasiperiodic Polarized Emissions from Kink Structure in Magnetized Relativistic Jets}",
      journal = {\apj},
         year = 2025,
        month = dec,
       volume = {995},
       number = {1},
          eid = {76},
        pages = {76},
          doi = {10.3847/1538-4357/ae1a6f},
archivePrefix = {arXiv},
       eprint = {2511.03140},
 primaryClass = {astro-ph.HE},
       adsurl = {https://ui.adsabs.harvard.edu/abs/2025ApJ...995...76H}
}

@ARTICLE{bronzwaer2018,
	author = {{Bronzwaer}, T. and {Davelaar}, J. and {Younsi}, Z. and {Mo{\'s}cibrodzka}, M. and {Falcke}, H. and {Kramer}, M. and {Rezzolla}, L.},
	title = "{RAPTOR. I. Time-dependent radiative transfer in arbitrary spacetimes}",
	journal = {\aap},
	year = 2018,
	month = may,
	volume = {613},
	eid = {A2},
	pages = {A2},
	doi = {10.1051/0004-6361/201732149},
	archivePrefix = {arXiv},
	eprint = {1801.10452},
	primaryClass = {astro-ph.HE},
	adsurl = {https://ui.adsabs.harvard.edu/abs/2018A&A...613A...2B}
}

@ARTICLE{bronzwaer2020,
	author = {{Bronzwaer}, T. and {Younsi}, Z. and {Davelaar}, J. and {Falcke}, H.},
	title = "{RAPTOR. II. Polarized radiative transfer in curved spacetime}",
	journal = {\aap},
	year = 2020,
	month = sep,
	volume = {641},
	eid = {A126},
	pages = {A126},
	doi = {10.1051/0004-6361/202038573},
	archivePrefix = {arXiv},
	eprint = {2007.03045},
	primaryClass = {astro-ph.HE},
	adsurl = {https://ui.adsabs.harvard.edu/abs/2020A&A...641A.126B}
}

@ARTICLE{tsunetoe2026,
       author = {{Tsunetoe}, Yuh and {Pesce}, Dominic W. and {Narayan}, Ramesh},
        title = "{Slow-light Effect in the Jet-launching Region of M87}",
      journal = {\apj},
         year = 2026,
        month = mar,
       volume = {1000},
       number = {1},
          eid = {29},
        pages = {29},
          doi = {10.3847/1538-4357/ae43e7},
archivePrefix = {arXiv},
       eprint = {2512.02113},
 primaryClass = {astro-ph.HE},
       adsurl = {https://ui.adsabs.harvard.edu/abs/2026ApJ..1000...29T}
}

@ARTICLE{mizuno2014,
       author = {{Mizuno}, Yosuke and {Hardee}, Philip E. and {Nishikawa}, Ken-Ichi},
        title = "{Spatial Growth of the Current-driven Instability in Relativistic Jets}",
      journal = {\apj},
         year = 2014,
        month = apr,
       volume = {784},
       number = {2},
          eid = {167},
        pages = {167},
          doi = {10.1088/0004-637X/784/2/167},
archivePrefix = {arXiv},
       eprint = {1402.2370},
 primaryClass = {astro-ph.HE},
       adsurl = {https://ui.adsabs.harvard.edu/abs/2014ApJ...784..167M}
}

@ARTICLE{urry1995,
       author = {{Urry}, C. Megan and {Padovani}, Paolo},
        title = "{Unified Schemes for Radio-Loud Active Galactic Nuclei}",
      journal = {\pasp},
         year = 1995,
        month = sep,
       volume = {107},
        pages = {803},
          doi = {10.1086/133630},
archivePrefix = {arXiv},
       eprint = {astro-ph/9506063},
       adsurl = {https://ui.adsabs.harvard.edu/abs/1995PASP..107..803U}
}

@ARTICLE{younsi2012,
       author = {{Younsi}, Z. and {Wu}, K. and {Fuerst}, S.~V.},
        title = "{General relativistic radiative transfer: formulation and emission from structured tori around black holes}",
      journal = {\aap},
         year = 2012,
        month = sep,
       volume = {545},
          eid = {A13},
        pages = {A13},
          doi = {10.1051/0004-6361/201219599},
archivePrefix = {arXiv},
       eprint = {1207.4234},
 primaryClass = {astro-ph.HE},
       adsurl = {https://ui.adsabs.harvard.edu/abs/2012A&A...545A..13Y}
}

@ARTICLE{moscibrodzka2018,
       author = {{Mo{\'s}cibrodzka}, M. and {Gammie}, C.~F.},
        title = "{IPOLE - semi-analytic scheme for relativistic polarized radiative transport}",
      journal = {\mnras},
         year = 2018,
        month = mar,
       volume = {475},
       number = {1},
        pages = {43-54},
          doi = {10.1093/mnras/stx3162},
archivePrefix = {arXiv},
       eprint = {1712.03057},
 primaryClass = {astro-ph.HE},
       adsurl = {https://ui.adsabs.harvard.edu/abs/2018MNRAS.475...43M}
}

@ARTICLE{raiteri2017,
       author = {{Raiteri}, C. M. and {Villata}, M. and others},
        title = "{Blazar spectral variability as explained by a twisted inhomogeneous jet}",
      journal = {\nat},
         year = 2017,
       volume = {552},
        pages = {374-377},
          doi = {10.1038/nature24623},
archivePrefix = {arXiv},
       eprint = {1712.02098}
}

@ARTICLE{marscher2010,
       author = {{Marscher}, Alan P. and {Jorstad}, Svetlana G. and {Larionov}, Valeri M. and others},
        title = "{Probing the Inner Jet of the Quasar PKS 1510-089 with Multi-waveband Monitoring during Strong Gamma-ray Activity}",
      journal = {\apjl},
         year = 2010,
       volume = {710},
        pages = {L126-L131},
          doi = {10.1088/2041-8205/710/2/L126},
archivePrefix = {arXiv},
       eprint = {1001.2574}
}

@ARTICLE{zhou2026,
       author = {{Zhou}, Fan and {Huang}, Jiewei and {Li}, Yuehang and {Guo}, Minyong and {Chen}, Bin},
        title = "{CoportSL: A Contribution-constrained Hybrid Slow-light Framework for Time-dependent Polarized GRMHD Imaging}",
      journal = {arXiv e-prints},
         year = 2026,
        month = sep,
          eid = {arXiv:2609.06607},
        pages = {arXiv:2609.06607},
          doi = {10.48550/arXiv.2609.06607},
archivePrefix = {arXiv},
       eprint = {2609.06607},
 primaryClass = {astro-ph.HE},
       adsurl = {https://ui.adsabs.harvard.edu/abs/2026arXiv260906607Z}
}

@ARTICLE{aloy2003,
       author = {{Aloy}, Miguel-{\'A}ngel and {Mart{\'\i}}, Jos{\'e}-Mar{\'\i}a and {G{\'o}mez}, Jos{\'e}-Lu{\'\i}s and {Agudo}, Iv{\'a}n and {M{\"u}ller}, Ewald and {Ib{\'a}{\~n}ez}, Jos{\'e}-Mar{\'\i}a},
        title = "{Three-dimensional Simulations of Relativistic Precessing Jets Probing the Structure of Superluminal Sources}",
      journal = {\apjl},
         year = 2003,
        month = mar,
       volume = {585},
       number = {2},
        pages = {L109-L112},
          doi = {10.1086/374543},
archivePrefix = {arXiv},
       eprint = {astro-ph/0302123},
 primaryClass = {astro-ph},
       adsurl = {https://ui.adsabs.harvard.edu/abs/2003ApJ...585L.109A}
}

@ARTICLE{whitehead2026,
       author = {{Whitehead}, Henry and {Elley}, Emma L. and {Everett}, Christoper N.},
        title = "{cuDART: a GPU-accelerated ray tracing code for generating synthetic observations of relativistic astrophysical sources}",
      journal = {arXiv e-prints},
         year = 2026,
        month = sep,
          eid = {arXiv:2609.09322},
        pages = {arXiv:2609.09322},
          doi = {10.48550/arXiv.2609.09322},
archivePrefix = {arXiv},
       eprint = {2609.09322},
 primaryClass = {astro-ph.HE},
       adsurl = {https://ui.adsabs.harvard.edu/abs/2026arXiv260909322W}
}

@ARTICLE{saiz-perez2025,
       author = {{Saiz-P{\'e}rez}, Ainara and {Fromm}, Christian M. and {Perucho}, Manel and {Porth}, Oliver and {Kadler}, Matthias and {Mizuno}, Yosuke and {Chael}, Andrew and {Mannheim}, Karl},
        title = "{Probing jet dynamics and collimation in radio galaxies: Application to NGC 1052}",
      journal = {\aap},
         year = 2025,
        month = jan,
       volume = {693},
          eid = {A169},
        pages = {A169},
          doi = {10.1051/0004-6361/202451698},
archivePrefix = {arXiv},
       eprint = {2412.02358},
 primaryClass = {astro-ph.HE},
       adsurl = {https://ui.adsabs.harvard.edu/abs/2025A&A...693A.169S}
}

@ARTICLE{liska2018,
       author = {{Liska}, Matthew and {Hesp}, Casper and {Tchekhovskoy}, Alexander and {Ingram}, Adam and {van der Klis}, Michiel and {Markoff}, Sera},
        title = "{Formation of precessing jets by tilted black hole discs in 3D general relativistic MHD simulations}",
      journal = {\mnras},
         year = 2018,
       volume = {474},
       number = {1},
        pages = {L81--L85},
          doi = {10.1093/mnrasl/slx174},
archivePrefix = {arXiv},
       eprint = {1707.06619},
 primaryClass = {astro-ph.HE}
}

@ARTICLE{choi2007,
       author = {{Choi}, Eunwoo and {Wiita}, Paul J. and {Ryu}, Dongsu},
        title = "{Hydrodynamic Interactions of Relativistic Extragalactic Jets with Dense Clouds}",
      journal = {\apj},
         year = 2007,
       volume = {655},
       number = {2},
        pages = {769--780},
          doi = {10.1086/510120},
archivePrefix = {arXiv},
       eprint = {astro-ph/0610474}
}
\bibliographystyle{aasjournalv7}
\end{document}